\documentclass[aps,prd,reprint,superscriptaddress,nofootinbib,noeprint,
               amsmath,amssymb,floatfix]{revtex4-2}
\usepackage[T1]{fontenc}
\usepackage{lmodern}
\usepackage{booktabs,microtype}
\usepackage{tikz}
\usetikzlibrary{arrows.meta}
\usepackage[hypertexnames=false,hidelinks]{hyperref}

\hypersetup{pdftitle={Instanton effects on mass spectra and radiative transitions in heavy quarkonium},pdfauthor={Jongsuk Kim, Ki-Hoon Hong, and June-Young Kim}}
\begin{document}
\title{Instanton effects on mass spectra and radiative transitions in heavy quarkonium}
\author{Jongsuk Kim}
\email{12191936@inha.edu}
\affiliation{Department of Physics, Inha University, Incheon 22212,
Republic of Korea}
\author{Ki-Hoon Hong}
\email{kihoon7065@gmail.com}
\affiliation{Quantum AI Innovative Technology Institute (Q-AIT), Hoseo University,
Asan 31499, Republic of Korea}
\author{June-Young Kim}
\email{jun-young.kim@inha.ac.kr}
\affiliation{Department of Physics, Inha University, Incheon 22212,
Republic of Korea}
\affiliation{Institute of Quantum Science, Inha University, Incheon 22212,
Republic of Korea}

\date{December 2026}

\begin{abstract}
We study how instantons affect the mass spectra and radiative
transitions of bottomonium and charmonium. Using a nonrelativistic
Hamiltonian with the Cornell potential and its spin-dependent
corrections, we compare predictions obtained without (Model~I)
and with (Model~II) instanton interactions. The central instanton
potential is independent of the heavy-quark mass $m_Q$, whereas
the spin-dependent terms are suppressed by $1/m_Q^2$.
The spin-spin term contributes positively to the $1S$ and $2S$
hyperfine splittings, with smaller contributions in bottomonium
than in charmonium. Since this term shifts all three $1^3D_J$
levels equally, the fine structure of the triplet is determined
by the spin-orbit and tensor interactions.
The recent Belle and Belle~II measurements of the $1^3D_1$
and $1^3D_3$ bottomonium masses allow us to compare this fine
structure with that of charmonium.
In both systems, the instanton spin-orbit interaction increases
the two mass splittings between adjacent $1^3D_J$ levels.
The instanton tensor interaction partly offsets this increase
for $1^3D_2-1^3D_1$ but enhances it for $1^3D_3-1^3D_2$.
Compared with Model~I, Model~II brings both splittings
closer to experiment. The discrepancy for the
$1^3D_3-1^3D_2$ splitting decreases by $32\%$ in bottomonium
and $27\%$ in charmonium.
Among the electric dipole (E1) and magnetic dipole (M1)
transitions considered, the $3S\to1P$ E1 widths exhibit
the largest relative decrease from Model~I to Model~II.
Our results show that even in bottomonium, the central
and spin-dependent instanton interactions make appreciable
contributions to the $3S\to1P$ E1 widths and the
$1^3D_3-1^3D_2$ mass splitting, respectively.
\end{abstract}

\maketitle

\section{Introduction}
Heavy quarkonia are bound states of a heavy quark and its
antiquark. Charmonium ($c\bar c$) was discovered in 1974 with
the observation of the $J/\psi$~\cite{E598:1974sol,SLAC-SP-017:1974ind}
and bottomonium ($b\bar b$) in 1977 with the observation of
the $\Upsilon$~\cite{Herb:1977ek}. Since the quark and antiquark
move nonrelativistically in the meson rest frame, their relative
motion can be described by the Schr\"odinger
equation~\cite{Eichten:1978tg,Eichten:2007qx}. The Cornell
potential~\cite{Eichten:1978tg} models the static quark-antiquark
interaction by combining a Coulomb-like term from one-gluon
exchange at short distances with a linear confining term at
large distances. Lattice QCD calculations of the static energy
support this form~\cite{Bali:2000gf}.

The Cornell potential is independent of spin and thus leaves
states with the same radial quantum number $n$ and orbital
angular momentum $L$ degenerate. The observed mass splittings
within each $nL$ multiplet arise from spin-dependent interactions.
In potential nonrelativistic QCD, these interactions first
appear at order $1/m_Q^2$, where $m_Q$ is the heavy-quark
mass~\cite{Brambilla:2004jw}. The quark and antiquark spins
each couple to the chromomagnetic field at order $1/m_Q$.
Correlations of the chromomagnetic fields at the positions
of the quark and antiquark generate the spin-spin and tensor
interactions. The spin-orbit interaction receives contributions
from correlations between the chromoelectric and chromomagnetic
fields~\cite{Eichten:1980mw}. Potential models incorporating
these interactions have been used to predict mass splittings
within excited charmonium~\cite{Barnes:2005pb} and bottomonium
multiplets~\cite{Godfrey:2015dia,Segovia:2016xqb,Deng:2016ktl}.

Nonperturbative fluctuations of the QCD vacuum affect both
the static quark-antiquark potential and the gluon field
correlations responsible for the mass
splittings~\cite{Voloshin:1978hc,Leutwyler:1980tn,Dosch:1988ha}.
In the instanton liquid model, these fluctuations arise from
a dilute ensemble of instantons and anti-instantons. These
localized classical solutions of the Euclidean Yang-Mills
equations describe tunneling between vacua with different
winding numbers. The ensemble has a mean instanton size $\bar\rho\simeq 1/3~\mathrm{fm}$
and a mean separation $R\simeq 1~\mathrm{fm}$~\cite{Schafer:1996wv}.
For light quarks, the delocalization of the quark zero modes
in this ensemble leads to spontaneous chiral symmetry
breaking~\cite{Schafer:1996wv}. For heavy quarks, averaging
the Wilson loop over the ensemble gives the instanton
contributions to the heavy-quark mass and the static
potential~\cite{Diakonov:1989un}. Gluon field correlations
along the loop generate the spin-dependent
potentials~\cite{Eichten:1980mw,Yakhshiev:2016keg,Yakhshiev:2018juj,Musakhanov:2020hvk}.

Previous calculations of the charmonium
spectrum~\cite{Yakhshiev:2018juj} and radiative
transitions~\cite{Hong:2022sht} included both the central
and spin-dependent instanton potentials. An earlier study of
bottomonium masses and radiative widths~\cite{Pandya:2021vby}
included the central instanton potential but attributed all
spin dependence to confined one-gluon exchange. Here we include both the
central and spin-dependent instanton potentials in bottomonium
and charmonium, using the same instanton size and density for
both systems. The central instanton potential is
independent of the heavy-quark mass. The factor $1/m_Q^2$ in
the spin-dependent potentials suggests a smaller effect in
bottomonium, but the corresponding matrix elements also depend
on the spatial extent of the bound state.

The $1^3D_J$ triplets are particularly useful for studying
this mass dependence. Since the spin-spin interaction shifts
all three levels equally, the two splittings between adjacent
levels probe different linear combinations of the spin-orbit
and tensor matrix elements. Belle and Belle~II recently measured
the $1^3D_1$ and $1^3D_3$ bottomonium masses for the first
time~\cite{Belle:2026aew}.
Together with the known $1^3D_2$ mass, these measurements allow
us to compare both splittings with those in charmonium.

To quantify the effect of instantons, we compare two
nonrelativistic Hamiltonians. Model~I includes the Cornell
potential and its spin-dependent corrections. In Model~II,
we add the central and spin-dependent instanton potentials,
using the instanton parameters of Ref.~\cite{Hong:2022sht}.
For each system, we determine the free parameters of the two
models independently from the same $1S$, $2S$, and $1P$ masses,
leaving both $1D$ splittings as predictions. We then examine
how much of the change in each splitting from Model~I to
Model~II arises directly from the instanton spin-orbit
and tensor interactions.

Even when the predicted masses change little, the radial
integrals entering the radiative decay widths can differ
between the two models. We calculate the relative changes
in the electric dipole (E1) and magnetic dipole (M1) widths
from Model~I to Model~II and compare them for corresponding
transitions in bottomonium and charmonium. Where experimental
masses are available, we also use them to calculate the
photon energies and recoil factors.

Section~\ref{sec:potential} presents the two Hamiltonians and
the E1 and M1 transition operators. In Sec.~\ref{sec:results},
we compare the calculated mass spectra and radiative widths
with experiment~\cite{ParticleDataGroup:2026mpi,Belle:2026aew}.
Section~\ref{sec:conclusions} summarizes our results.

\section{Heavy quarkonium Hamiltonian and electromagnetic transitions}
\label{sec:potential}

\subsection{Cornell interaction (Model~I)}
\label{sec:modelI}

In Model~I, we use the Cornell potential $V_{\rm Cornell}(r)$
to describe the static $Q\bar Q$ interaction, where $Q=b$ for
bottomonium and $Q=c$ for charmonium.
To account for the splittings within each $nL$ multiplet,
we supplement this spin-independent potential with the leading
spin-dependent interaction $V_{\rm SD}^{C}$. In the center-of-mass
frame, the Hamiltonian then reads
\begin{equation}
 H_{\mathrm{I}}=2m_{Q}+\frac{\mathbf p^2}{m_{Q}}
                +V_{\rm Cornell}+V_{\rm SD}^{C},
 \label{eq:HI}
\end{equation}
where $m_Q$ is the heavy-quark mass and $\mathbf p$ is the
relative momentum of the quark and antiquark.

\subsubsection{Central potential}
\label{sec:central}

At short distances, one-gluon exchange gives rise to an attractive
Coulomb interaction in the color-singlet $Q\bar Q$ channel. At large
separations, the energy stored in the gluon flux tube grows linearly
with its length~\cite{Bali:2000gf}. The Cornell
potential combines these two limits~\cite{Eichten:1978tg,Eichten:2007qx},
\begin{subequations}\label{eq:cornell}
\begin{align}
  V_{\rm Cornell}(r)&=V_v(r)+V_s(r), \label{eq:cornell_sum}\\[0.5ex]
  V_v(r)&=-\frac{4\alpha_s}{3r}, \label{eq:cornell_coulomb}\\[0.5ex]
  V_s(r)&=\sigma_{\rm con}r, \label{eq:cornell_linear}
\end{align}
\end{subequations}
where $r=|\mathbf r|$ is the quark-antiquark separation and
$\alpha_s$ is the effective strong coupling. The string tension $\sigma_{\rm con}$ is
the energy per unit length of the flux tube.

\subsubsection{Spin-dependent interactions}
\label{sec:spin}

At order $1/m_{Q}^2$, the spin-dependent interaction in
Eq.~\eqref{eq:HI} consists of spin-spin, spin-orbit, and tensor
terms~\cite{Eichten:1980mw},
\begin{subequations}\label{eq:cornell_spin}
\begin{align}
 V_{\rm SD}^{C}(r) &=
 V_{SS}^{C}(r)\,\mathbf S_{Q}\!\cdot\!\mathbf S_{\bar Q}
 +V_{LS}^{C}(r)\,\mathbf L\!\cdot\!\mathbf S+V_T^{C}(r)\,T ,
 \label{eq:VSD}\\[1ex]
 T &=3(\mathbf S_{Q}\!\cdot\!\hat{\mathbf r})
        (\mathbf S_{\bar Q}\!\cdot\!\hat{\mathbf r})
        -\mathbf S_{Q}\!\cdot\!\mathbf S_{\bar Q},
 \label{eq:tensor_operator}
\end{align}
\end{subequations}
where $\hat{\mathbf r}=\mathbf r/r$ and
$\mathbf S=\mathbf S_{Q}+\mathbf S_{\bar Q}$ is the total spin.
The total angular momentum is $\mathbf J=\mathbf L+\mathbf S$.
The spin-spin interaction gives rise to the hyperfine splittings
between $\Upsilon(1S)$ and $\eta_b(1S)$ and between $J/\psi$ and
$\eta_c(1S)$. The spin-orbit and tensor interactions, in turn,
give rise to the fine structure of the $1^3P_J$ and $1^3D_J$
triplets.

We express the three radial potentials in Eq.~\eqref{eq:VSD}
in terms of derivatives of $V_v$ and $V_s$~\cite{Eichten:1980mw,Barnes:2005pb},
\begin{subequations}\label{eq:cornell_radial}
\begin{align}
 V_{SS}^{C}(r)&=\frac{2}{3m_{Q}^2}\nabla^2V_v(r), \label{eq:VSS_gen}\\[0.5ex]
 V_{LS}^{C}(r)&=\frac{1}{2m_{Q}^2r}\left[3V_v'(r)-V_s'(r)\right],
 \label{eq:VLS_gen}\\[0.5ex]
 V_T^{C}(r)&=\frac{1}{3m_{Q}^2}\left[\frac{V_v'(r)}{r}-V_v''(r)\right],
 \label{eq:VT_gen}
\end{align}
\end{subequations}
where primes denote derivatives with respect to $r$.
The Coulomb term $V_v$ in Eq.~\eqref{eq:cornell_coulomb} contributes
to all three potentials, while the linear confining term $V_s$ in
Eq.~\eqref{eq:cornell_linear} contributes only to the spin-orbit
potential in Eq.~\eqref{eq:VLS_gen}.

Since $\nabla^2(1/r)=-4\pi\delta^3(\mathbf r)$, Eq.~\eqref{eq:VSS_gen}
gives a contact interaction proportional to $\delta^3(\mathbf r)$.
We regularize this contact term by replacing the delta function
with a normalized Gaussian of range $1/\sigma_{\rm smear}$~\cite{Barnes:2005pb,Hong:2022sht}.
We use the same Gaussian in the calculation of the mass splittings
and the radial wave functions for M1 transitions in Sec.~\ref{sec:em}.
With this replacement, Eqs.~\eqref{eq:VSS_gen}-\eqref{eq:VT_gen}
take the explicit form
\begin{subequations}\label{eq:cornell_explicit}
\begin{align}
 V_{SS}^{C}(r)&=\frac{32\pi\alpha_s}{9m_{Q}^2}
 \left(\frac{\sigma_{\rm smear}}{\sqrt\pi}\right)^3
 e^{-\sigma_{\rm smear}^2r^2}, \label{eq:VSS}\\[0.5ex]
 V_{LS}^{C}(r)&=\frac{1}{2m_{Q}^2r}
 \left(\frac{4\alpha_s}{r^2}-\sigma_{\rm con}\right), \label{eq:VLS}\\[0.5ex]
 V_T^{C}(r)&=\frac{4\alpha_s}{3m_{Q}^2r^3}.
 \label{eq:VT}
\end{align}
\end{subequations}

\subsection{Instanton contributions (Model~II)}
\label{sec:modelII}

Instantons contribute to the spin-spin and tensor interactions
when the quark and antiquark spins couple to the
chromomagnetic field of the same instanton or anti-instanton~\cite{Eichten:1980mw,Yakhshiev:2016keg}.
Instantons also contribute to the static $Q\bar Q$
potential and the spin-orbit interaction~\cite{Diakonov:1989un,Yakhshiev:2016keg}.
In Model~II, we add the central and spin-dependent instanton
potentials to the Hamiltonian in Eq.~\eqref{eq:HI},
\begin{equation}
 H_{\mathrm{II}}=2m_{Q}+\frac{\mathbf p^2}{m_{Q}}
                 +V_{\rm Cornell}+V_{\rm inst}
                 +V_{\rm SD}^{C}+V_{\rm SD}^{\rm inst}.
 \label{eq:HII}
\end{equation}
To calculate $V_{\rm inst}$ and $V_{\rm SD}^{\rm inst}$, we
fix the size of each instanton and anti-instanton at the mean
$\bar\rho$ and average over their positions and color
orientations~\cite{Schafer:1996wv,Yakhshiev:2016keg,Hong:2022sht}.
Their total number per unit Euclidean four-volume is
$n_{\rm inst}=R^{-4}$. Since the packing fraction
$\lambda=n_{\rm inst}\bar\rho^4=(\bar\rho/R)^4\approx0.012$
is small, we evaluate both instanton potentials to first order in $\lambda$.

\subsubsection{Central potential}
\label{sec:ilm}

\begin{figure}[t]
\centering
\begin{tikzpicture}[
  x=1mm,y=1mm,font=\small,
  time line/.style={line width=0.95pt},
  space line/.style={line width=0.65pt},
  path arrow/.style={-{Latex[length=2.5mm,width=1.8mm]},line width=0.65pt},
  guide/.style={black!60,line width=0.35pt},
  dimension/.style={{Stealth[length=1.65mm,width=1.2mm]}-{Stealth[length=1.65mm,width=1.2mm]},line width=0.4pt}
]
  \draw[time line] (0,0) -- (54,0) (54,19) -- (0,19);
  \draw[space line] (54,0) -- (54,19) (0,19) -- (0,0);
  \draw[path arrow] (24,0) -- (28.25,0);
  \draw[path arrow] (30,19) -- (25.75,19);
  \draw[path arrow] (54,6) -- (54,10.75);
  \draw[path arrow] (0,13) -- (0,8.25);
  \node[left=1.2mm,inner sep=0pt] at (0,0) {$(\mathbf x_1,0)$};
  \node[left=1.2mm,inner sep=0pt] at (0,19) {$(\mathbf x_2,0)$};
  \node[right=1.2mm,inner sep=0pt] at (54,0) {$(\mathbf x_1,\mathcal T)$};
  \node[right=1.2mm,inner sep=0pt] at (54,19) {$(\mathbf x_2,\mathcal T)$};
  \node at (6,3.8) {$Q$};
  \node at (6,15.2) {$\bar Q$};
  \node at (27,9.5) {$C$};
  \draw[guide] (0,-1.1) -- (0,-6.8) (54,-1.1) -- (54,-6.8)
               (66,0) -- (71,0) (66,19) -- (71,19);
  \draw[dimension] (0,-5.3) -- node[fill=white,inner sep=1.2mm] {$\mathcal T$} (54,-5.3);
  \draw[dimension] (69.5,0) -- node[fill=white,inner sep=0.7mm] {$r$} (69.5,19);
\end{tikzpicture}
\caption{Wilson loop in Eq.~\eqref{eq:wilson_loop}. Each corner is labeled by
its spatial position and Euclidean time. The arrows show the direction
of integration along $C$.}
\label{fig:wilson}
\end{figure}
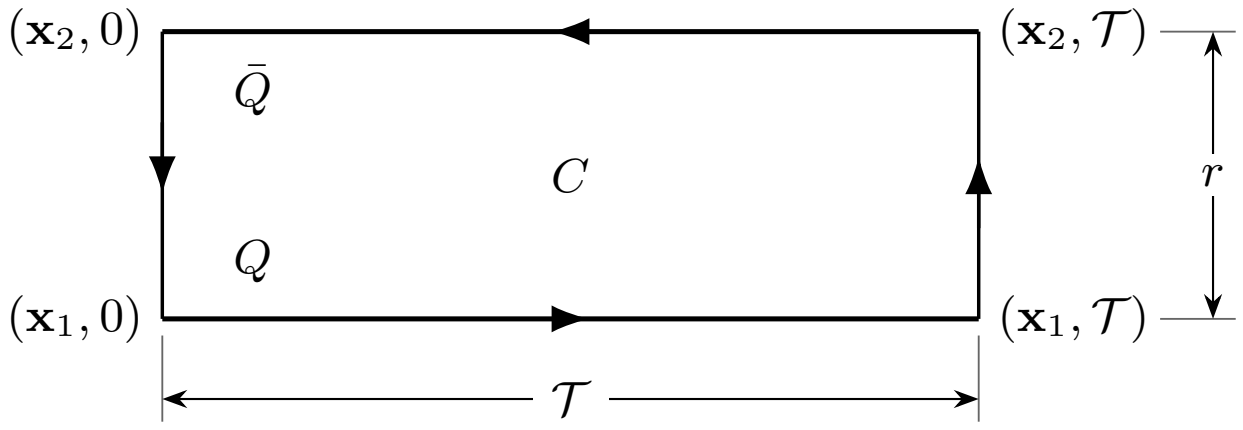

To obtain $V_{\rm inst}(r)$, we consider a static quark at
$\mathbf x_1$ and a static antiquark at $\mathbf x_2$, separated by
\mbox{$r=|\mathbf x_1-\mathbf x_2|$}. The two temporal Wilson lines in
Fig.~\ref{fig:wilson} describe the propagation of the static quark
and antiquark in the gauge field over a Euclidean time interval
$\mathcal T$. Spatial Wilson lines at the initial and final times
close the rectangular contour $C$.
The Wilson loop around $C$ gives
the static color-singlet $Q\bar Q$ correlator with the rest-mass
factor $e^{-2m_{Q}\mathcal T}$ removed~\cite{Bali:2000gf}. Since
$W(r,\mathcal T)\propto e^{-V_{\rm inst}(r)\mathcal T}$ at large
$\mathcal T$, we extract the static potential from $\ln W$~\cite{Diakonov:1989un,Yakhshiev:2016keg,Hong:2022sht},
\begin{subequations}\label{eq:wilson}
\begin{align}
  W(r,\mathcal T)&=\frac{1}{N_c}\left\langle{\rm Tr}_c\,\mathcal P
   \exp\!\left(ig\oint_C A_\mu\,dx_\mu\right)\right\rangle_{\rm inst},
   \label{eq:wilson_loop}\\[0.5ex]
  V_{\rm inst}(r)&=-\lim_{\mathcal T\to\infty}
   \frac{\ln W(r,\mathcal T)}{\mathcal T}.
 \label{eq:wilson_potential}
\end{align}
\end{subequations}
Here $A_\mu$ is the gauge field, $g$ is the gauge coupling,
$N_c=3$ is the number of colors,
$\mathcal P$ denotes path ordering along $C$, and
$\langle\cdots\rangle_{\rm inst}$ denotes the ensemble average.

In the limit $\mathcal T\to\infty$ at fixed $r$, only the two
temporal Wilson lines in Fig.~\ref{fig:wilson} contribute to the
potential. To leading order in $\lambda$, we evaluate both lines
in the field of a single instanton or anti-instanton centered at
$(\mathbf z,z_4)$~\cite{Diakonov:1989un,Yakhshiev:2016keg}.
The integral over $z_4$ gives a factor of $\mathcal T$ that
cancels the denominator in Eq.~\eqref{eq:wilson_potential}.
In the remaining spatial integral, the vector
$\mathbf n_i=\mathbf x_i-\mathbf z$ points from the
instanton center to source $i$, and $n_i=|\mathbf n_i|$.
A single instanton acts within an $\mathrm{SU}(2)$ subgroup of color
$\mathrm{SU}(3)$. In singular gauge, the path-ordered exponential
along the trajectory of source $i$ is an $\mathrm{SU}(2)$ rotation
about $\hat{\mathbf n}_i=\mathbf n_i/n_i$ with phase
\mbox{$\theta_i=\pi[1-n_i/\sqrt{n_i^2+\bar\rho^2}]$}~\cite{Diakonov:1989un}.
Taking the color trace and averaging over the instanton ensemble,
we obtain
\begin{equation}
 \begin{aligned}
  V_{\rm inst}(r)={}&\frac{2n_{\rm inst}}{N_c}\int d^3z\,
   \big[1-\cos\theta_1\cos\theta_2\\
  &\quad -(\hat{\mathbf n}_1\cdot\hat{\mathbf n}_2)
   \sin\theta_1\sin\theta_2\big].
 \end{aligned}
 \label{eq:single_inst}
\end{equation}
After integrating over the azimuthal angle about the quark-antiquark
axis, we can write the potential in terms of the dimensionless
variable $x=r/\bar\rho$,
\begin{equation}
 V_{\rm inst}(r)=\frac{4\pi\lambda}{N_c\bar\rho}\,\mathcal I(x),
 \label{eq:VI}
\end{equation}
where $\mathcal I(x)$ is a dimensionless function.
For fixed $\bar\rho$ and $R$, the central instanton potential is
the same in charmonium and bottomonium. Its expectation value
depends on the heavy-quark mass only through the radial wave function.
The potential vanishes at $r=0$, where the two temporal Wilson
lines cancel, and grows as $r^2$ for $r\ll\bar\rho$
[Eq.~\eqref{eq:single_inst}]. At $r\gg\bar\rho$, the quark and
antiquark interact independently with the ensemble, so
$V_{\rm inst}(r)$ approaches twice the instanton-induced mass
shift $\Delta M_Q$ of a single static
quark~\cite{Diakonov:1989un,Yakhshiev:2016keg,Hong:2022sht}.
To evaluate $V_{\rm inst}(r)$ over the full range of $r$, we use
the interpolation of $\mathcal I(x)$ given in Ref.~\cite{Hong:2022sht},
\begin{equation}
 \begin{aligned}
  \mathcal I_{\rm fit}(x)={}&I_0\Bigg[
   1+\sum_{i=1}^2\big(a_i x^{2(i-1)}+a_3(-b_3x)^i\big)e^{-b_ix^2}\\
  &\quad +\frac{a_3}{x}\left(1-e^{-b_3x^2}\right)\Bigg].
 \end{aligned}
 \label{eq:Ix}
\end{equation}
Here $I_0\equiv\mathcal I(\infty)\simeq4.41625$.
In both systems we keep the interpolation coefficients
fixed at the values of Ref.~\cite{Hong:2022sht},
\begin{subequations}\label{eq:fit_coefficients}
\begin{align}
  (a_1,a_2,a_3)&=(-1,0.128702,-1.1047), \label{eq:fit_a}\\[1ex]
  (b_1,b_2,b_3)&=(0.404875,0.453923,0.420733).
  \label{eq:fit_b}
\end{align}
\end{subequations}

\subsubsection{Spin-dependent interactions}
\label{sec:instspin}

The spin-dependent instanton interaction $V_{\rm SD}^{\rm inst}$
has the same three spin operators as $V_{\rm SD}^{C}$ in
Eq.~\eqref{eq:VSD}. In the instanton background, all three radial
potentials follow from derivatives of
$V_{\rm inst}(r)$~\cite{Yakhshiev:2016keg,Hong:2022sht}.

We expand the heavy-quark propagators in powers of $1/m_{Q}$ about
the static limit represented by the Wilson lines in Fig.~\ref{fig:wilson}.
At order $1/m_{Q}$, the spin couples to the chromomagnetic field
through $\boldsymbol\sigma\cdot\mathbf B$, where
$\boldsymbol\sigma$ denotes the Pauli matrices. The expectation
value of the static Wilson loop with a single chromomagnetic
field insertion vanishes. At order $1/m_{Q}^2$, a chromomagnetic
field insertion on each of the two temporal Wilson lines couples
the quark and antiquark spins.

For an instanton or anti-instanton, self-duality or anti-self-duality
relates the chromomagnetic and chromoelectric fields,
$\mathbf B=\pm\mathbf E$. The sign cancels in the product of two
chromomagnetic fields in the same instanton or anti-instanton background.
A spatial derivative of a temporal Wilson line inserts the
chromoelectric field along that line~\cite{Yakhshiev:2016keg}.
The interaction between the two spins thus takes the form
$S_{Q}^i S_{\bar Q}^j\partial_i\partial_j V_{\rm inst}/m_{Q}^2$,
where $\partial_i=\partial/\partial r_i$. For a central potential,
\begin{equation}
 \begin{aligned}
  \partial_i\partial_j V_{\rm inst}
  &={}\frac{\delta_{ij}}{3}\nabla^2 V_{\rm inst}\\
  &\quad +\left(\hat r_i\hat r_j-\frac{\delta_{ij}}{3}\right)
   \left(V_{\rm inst}''-\frac{V_{\rm inst}'}{r}\right).
 \end{aligned}
 \label{eq:inst_derivatives}
\end{equation}
Contracting Eq.~\eqref{eq:inst_derivatives} with $S_{Q}^i S_{\bar Q}^j$
gives a spin-spin term proportional to
$\mathbf S_{Q}\cdot\mathbf S_{\bar Q}$ and a tensor term proportional
to $T$ in Eq.~\eqref{eq:tensor_operator}.

The spin-orbit potential depends on correlations between the
chromoelectric and chromomagnetic fields on the same temporal
Wilson line ($V_1'$) and on different lines ($V_2'$). For equal
quark masses, the spin-orbit potential is
$(V_{\rm inst}'+2V_1'+2V_2')/(2m_{Q}^2r)$~\cite{Eichten:1980mw}.
In a single-instanton background,
$V_1'=-V_2'=-V_{\rm inst}'/2$~\cite{Hong:2022sht}, so the two
correlation terms cancel. The three radial potentials are therefore
\begin{subequations}\label{eq:VSDI}
\begin{align}
  V_{SS}^{\rm inst}(r)&=\frac{1}{3m_{Q}^2}
  \left(V_{\rm inst}''+\frac{2V_{\rm inst}'}{r}\right), \label{eq:VSS_inst}\\[0.5ex]
  V_{LS}^{\rm inst}(r)&=\frac{V_{\rm inst}'}{2m_{Q}^2r}, \label{eq:VLS_inst}\\[0.5ex]
  V_T^{\rm inst}(r)&=\frac{1}{3m_{Q}^2}
  \left(V_{\rm inst}''-\frac{V_{\rm inst}'}{r}\right).
  \label{eq:VT_inst}
\end{align}
\end{subequations}
The matrix elements of these potentials depend on the heavy-quark
mass through the factor $1/m_{Q}^2$ and the radial wave functions.
We evaluate the derivatives using Eq.~\eqref{eq:Ix}. Near the
origin, $V_{\rm inst}(r)=\kappa r^2+\cdots$, so
$V_{SS}^{\rm inst}$ tends to $2\kappa/m_{Q}^2$ and
$V_T^{\rm inst}$ vanishes.

In what follows, $V_{SS}$, $V_{LS}$, and $V_T$ denote the full
radial potentials in the model under consideration. For example,
$V_{SS}=V_{SS}^{C}$ in Model~I and
$V_{SS}=V_{SS}^{C}+V_{SS}^{\rm inst}$ in Model~II.
The smeared one-gluon-exchange term is concentrated near the
origin, while the instanton term varies over distances of order
$\bar\rho$.

\subsection{Electric and magnetic dipole transitions}
\label{sec:em}

In both models the photon couples to the heavy-quark
electromagnetic current $e e_{Q}\bar Q\gamma^\mu Q$, where
$e_b=-1/3$, $e_c=2/3$, and $\alpha=e^2/(4\pi)$.
Let $\mathbf r=\mathbf x_1-\mathbf x_2$ and
$\mathbf X=(\mathbf x_1+\mathbf x_2)/2$ be the relative and
center-of-mass coordinates of the $Q\bar Q$ pair.
Since the quark and antiquark have opposite charges, the electric
dipole operator is $e e_{Q}\mathbf r$, and the magnetic field couples
to the difference of their spins. In the long-wavelength limit,
the interaction Hamiltonian reads~\cite{Barnes:2005pb,Hong:2022sht}
\begin{equation}
 \begin{aligned}
  H_\gamma&=-e e_{Q}\,\mathbf r\cdot\mathbf E_\gamma(\mathbf X)\\
  &\quad -\frac{e e_{Q}}{2m_{Q}}
   (\boldsymbol\sigma_{Q}-\boldsymbol\sigma_{\bar Q})\cdot\mathbf B_\gamma(\mathbf X),
 \end{aligned}
 \label{eq:photon}
\end{equation}
where $\mathbf E_\gamma$ and $\mathbf B_\gamma$ are the photon
fields. In the rest frame of the initial state, the photon and
final-state energies are determined by the masses $M_i$ and $M_f$,
\begin{subequations}\label{eq:photon_energies}
\begin{align}
 E_\gamma&=\frac{M_i^2-M_f^2}{2M_i}, \label{eq:Egamma}\\[0.5ex]
 E_f&=M_i-E_\gamma . \label{eq:Ef}
\end{align}
\end{subequations}

The electric dipole (E1) operator acts on the relative coordinate
and leaves the total spin $S$ unchanged. It connects states with
$\Delta L=\pm1$ and $\Delta J=0,\pm1$, excluding $J_i=J_f=0$.
Summing over final polarizations and averaging over initial ones
gives~\cite{Barnes:2005pb,Hong:2022sht}
\begin{subequations}\label{eq:E1_terms}
\begin{align}
 \Gamma_{\rm E1}&=\frac{4}{3} e_{Q}^2\alpha\, C_{fi}\,
 E_\gamma^3\frac{E_f}{M_i}\,|I_{fi}|^2, \label{eq:E1}\\[0.5ex]
 I_{fi}&=\int_0^\infty u_f(r)\,r\,u_i(r)\,dr, \label{eq:Ifi}\\[0.5ex]
 C_{fi}&=\max(L_i,L_f)(2J_f+1)
 \begin{Bmatrix}L_f&J_f&S\\J_i&L_i&1\end{Bmatrix}^{\!2}.
 \label{eq:Cfi}
\end{align}
\end{subequations}
Here $u(r)=rR(r)$ is the reduced radial wave function, normalized
by $\int_0^\infty |u(r)|^2dr=1$, and the braces in
Eq.~\eqref{eq:Cfi} denote a Wigner $6j$ symbol. The factor $E_f/M_i$
accounts for recoil in the two-body phase space. We use the same
factor for M1 transitions~\cite{Hong:2022sht}.

For E1 transitions we use the radial wave functions of the
spin-independent Hamiltonian. The spin-dependent interactions
shift the masses to first order and thus modify the photon energies
and recoil factors. For fixed $n$ and $n'$, the three
$n^3S_1\to n'{}^3P_J\gamma$ transitions in a given system
have the same radial integral $I_{fi}$. In Eq.~\eqref{eq:E1}, only the angular
factor $C_{fi}=(2J+1)/9$, the photon energy $E_\gamma$, and the
recoil factor $E_f/M_i$ depend on $J$.

The magnetic dipole (M1) operator in Eq.~\eqref{eq:photon}
preserves $L$ and connects the spin triplet to the spin singlet.
For $n^3S_1\to n'{}^1S_0\gamma$, the width in the
long-wavelength limit is~\cite{Hong:2022sht}
\begin{equation}
 \begin{aligned}
  \Gamma_{\rm M1}&=\frac{4}{3}\frac{e_{Q}^2\alpha}{m_{Q}^2}
   E_\gamma^3\frac{E_f}{M_i}\\
  &\quad\times
   \left|\int_0^\infty u_{f,s}(r)\,u_{i,t}(r)\,dr\right|^2 .
 \end{aligned}
 \label{eq:M1}
\end{equation}

Here $t$ and $s$ denote the triplet and singlet, respectively.
In a spin-independent potential, the triplet and singlet radial
wave functions are identical for the same $n$. The M1 overlap
is then unity for $n=n'$ and vanishes by orthogonality for
$n\ne n'$. All M1 transitions considered here are hindered, i.e.,
the initial and final states have different radial quantum numbers.

The spin-spin interaction modifies the triplet and singlet radial
wave functions differently, giving a nonzero overlap for $n\ne n'$.
To calculate this overlap, we solve separate $S$-wave equations with
$H_t=H_0+V_{SS}/4$ and $H_s=H_0-3V_{SS}/4$, where $H_0$ contains
the radial kinetic energy and the central potential.
Taking the matrix element of $H_t-H_s=V_{SS}$ between the initial
triplet and final singlet gives
\begin{equation}
 \int_0^\infty u_{f,s}u_{i,t}\,dr
 =\frac{\displaystyle\int_0^\infty u_{f,s}V_{SS}(r)u_{i,t}\,dr}
 {\epsilon_{i,t}-\epsilon_{f,s}} .
 \label{eq:overlap_identity}
\end{equation}
Here $\epsilon_{i,t}$ and $\epsilon_{f,s}$ are the eigenvalues of
$H_t$ and $H_s$, respectively. We solve the separate triplet and
singlet equations only to calculate the M1 overlap in
Eq.~\eqref{eq:overlap_identity}. Unless otherwise specified, we
calculate the photon energy and recoil factor for both E1 and M1
transitions using masses evaluated to first order in $V_{\rm SD}$.

\section{Numerical results}
\label{sec:results}

To calculate the mass spectra, we first solve the radial
Schr\"odinger equation for the spin-independent Hamiltonian. The central potential
is $V_{\rm cent}=V_{\rm Cornell}$ in Model~I and
$V_{\rm cent}=V_{\rm Cornell}+V_{\rm inst}$ in Model~II. With the
reduced mass $m_{Q}/2$, the radial equation for $u_{nL}(r)=rR_{nL}(r)$ reads
\begin{equation}
 \left[-\frac{1}{m_{Q}}\frac{d^2}{dr^2}
 +\frac{L(L+1)}{m_{Q} r^2}+V_{\rm cent}(r)\right]u_{nL}
 =E_{nL}u_{nL}.
 \label{eq:radial_sch}
\end{equation}
We impose $u(0)=u(r_{\max})=0$ with $r_{\max}=15~\mathrm{GeV}^{-1}$
($2.96$~fm) and solve Eq.~\eqref{eq:radial_sch} by centered finite
differences on a uniform grid of 15\,000 points. Since the spin
splittings are small compared with the radial and orbital excitation
energies, we treat $V_{\rm SD}$ in first-order perturbation theory.
For each state $n^{2S+1}L_J$, we add
$\langle V_{\rm SD}\rangle_{nLSJ}$ to the spin-independent
mass $M^{(0)}_{nL}=2m_{Q}+E_{nL}$. Here
$V_{\rm SD}=V_{\rm SD}^{C}$ in Model~I and
$V_{\rm SD}=V_{\rm SD}^{C}+V_{\rm SD}^{\rm inst}$ in Model~II.

\subsection{Model parameters and mass spectra}
\label{sec:spectrum}

\begin{table*}[t]
\centering
\caption{Model parameters for bottomonium and charmonium.
For each system we fit the two models independently to
the same five masses marked with asterisks in Table~\ref{tab:mass}.}
\label{tab:fit}
\small
\setlength{\tabcolsep}{3pt}
\renewcommand{\arraystretch}{1.06}
\begin{tabular*}{\textwidth}{@{\extracolsep{\fill}}llrrrr@{}}
\toprule
System & Model & $\alpha_s$ & $\sigma_{\rm con}$ (GeV$^2$) & $\sigma_{\rm smear}$ (GeV) & $m_Q$ (GeV) \\
\midrule
$b\bar b$ & I & 0.341061 & 0.210314 & 3.53233 & 4.724314 \\
 & II & 0.340268 & 0.188046 & 3.50426 & 4.727820 \\
\addlinespace[3pt]
$c\bar c$ & I & 0.525175 & 0.150961 & 1.30117 & 1.460031 \\
 & II & 0.505116 & 0.138449 & 1.29920 & 1.442732 \\
\bottomrule
\end{tabular*}
\end{table*}

\begin{table*}[t]
\centering
\caption{Bottomonium and charmonium masses in MeV. Asterisks mark
the five masses used in each fit. We take the five charmonium
inputs from Table~3 of Ref.~\cite{Hong:2022sht}. For the other
states we use the 2026
Particle Data Group (PDG) masses~\cite{ParticleDataGroup:2026mpi}
except for the $1^3D_J$ bottomonium triplet, for which we use
the Belle and Belle~II results~\cite{Belle:2026aew}. Daggers indicate
masses inferred from the measured $\Upsilon_2(1D)$ mass and the
splittings in Table~\ref{tab:1D}. For $\eta_b(2S)$ we quote the
Belle result in the PDG listing. The second uncertainty on each
$\chi_{bJ}(nP)$ mass comes from the parent mass and is common to
the triplet. A dash indicates that we use no experimental mass
for comparison.}
\label{tab:mass}
\small
\setlength{\tabcolsep}{2pt}
\renewcommand{\arraystretch}{1.07}
\begin{tabular*}{\textwidth}{@{\extracolsep{\fill}}llrrr@{\hspace{16pt}}llrrr@{}}
\toprule
\multicolumn{5}{c}{Bottomonium ($b\bar b$)} &
\multicolumn{5}{c}{Charmonium ($c\bar c$)}\\
\cmidrule(r){1-5}\cmidrule(l){6-10}
State & $n^{2S+1}L_J$ & Exp. & I & II & State & $n^{2S+1}L_J$ & Exp. & I & II \\
\midrule
$\eta_b(1S)^{*}$ & $1^1S_0$ & $9398.7\pm2.0$ & 9398.7 & 9398.7 & $\eta_c(1S)^{*}$ & $1^1S_0$ & $2983.9\pm0.4$ & 2983.9 & 2984.0 \\
$\Upsilon(1S)^{*}$ & $1^3S_1$ & $9460.40\pm0.10$ & 9460.4 & 9460.5 & $J/\psi^{*}$ & $1^3S_1$ & $3096.900\pm0.006$ & 3097.9 & 3098.3 \\
$\eta_b(2S)$ & $2^1S_0$ & $9999.0\pm3.5^{+2.8}_{-1.9}$~\cite{Belle:2012fkf} & 9996.0 & 9996.2 & $\eta_c(2S)$ & $2^1S_0$ & $3637.8\pm0.6$ & 3634.2 & 3635.4 \\
$\Upsilon(2S)^{*}$ & $2^3S_1$ & $10023.4\pm0.5$ & 10023.4 & 10023.4 & $\psi(2S)^{*}$ & $2^3S_1$ & $3686.097\pm0.025$ & 3686.8 & 3687.1 \\
\addlinespace[3pt]
$h_b(1P)^{*}$ & $1^1P_1$ & $9899.3\pm0.8$ & 9899.3 & 9898.7 & $h_c(1P)^{*}$ & $1^1P_1$ & $3525.38\pm0.11$ & 3520.6 & 3518.9 \\
$\chi_{b0}(1P)$ & $1^3P_0$ & $9859.44\pm0.42\pm0.31$ & 9865.2 & 9864.1 & $\chi_{c0}(1P)$ & $1^3P_0$ & $3415.50\pm0.19$ & 3427.2 & 3427.1 \\
$\chi_{b1}(1P)$ & $1^3P_1$ & $9892.78\pm0.26\pm0.31$ & 9893.3 & 9892.4 & $\chi_{c1}(1P)$ & $1^3P_1$ & $3510.67\pm0.05$ & 3509.1 & 3506.2 \\
$\chi_{b2}(1P)^{*}$ & $1^3P_2$ & $9912.21\pm0.26\pm0.31$ & 9912.2 & 9912.7 & $\chi_{c2}(1P)^{*}$ & $1^3P_2$ & $3556.17\pm0.07$ & 3559.3 & 3560.3 \\
\addlinespace[3pt]
$\eta_{b2}(1D)$ & $1^1D_2$ & - & 10158.0 & 10157.2 & $\eta_{c2}(1D)$ & $1^1D_2$ & - & 3810.1 & 3808.7 \\
$\Upsilon_1(1D)$ & $1^3D_1$ & $10155.2^{\dagger}$ & 10151.8 & 10150.2 & $\psi(3770)$ & $1^3D_1$ & $3773.7\pm0.7$ & 3797.3 & 3794.1 \\
$\Upsilon_2(1D)$ & $1^3D_2$ & $10167.0\pm1.0\pm0.2$ & 10157.6 & 10156.5 & $\psi_2(3823)$ & $1^3D_2$ & $3823.51\pm0.34$ & 3811.6 & 3808.8 \\
$\Upsilon_3(1D)$ & $1^3D_3$ & $10174.6^{\dagger}$ & 10161.0 & 10161.3 & $\psi_3(3842)$ & $1^3D_3$ & $3842.71\pm0.20$ & 3815.6 & 3816.9 \\
\addlinespace[3pt]
$\eta_b(3S)$ & $3^1S_0$ & - & 10368.5 & 10362.6 & $c\bar c$ & $3^1S_0$ & - & 4060.8 & 4053.2 \\
$\Upsilon(3S)$ & $3^3S_1$ & $10355.1\pm0.5$ & 10388.9 & 10382.4 & $c\bar c$ & $3^3S_1$ & - & 4098.9 & 4090.2 \\
\addlinespace[3pt]
$h_b(2P)$ & $2^1P_1$ & $10259.8\pm1.2$ & 10278.8 & 10275.0 & $c\bar c$ & $2^1P_1$ & - & 3952.2 & 3945.5 \\
$\chi_{b0}(2P)$ & $2^3P_0$ & $10232.5\pm0.4\pm0.5$ & 10249.4 & 10246.0 & $c\bar c$ & $2^3P_0$ & - & 3867.6 & 3865.3 \\
$\chi_{b1}(2P)$ & $2^3P_1$ & $10255.46\pm0.22\pm0.50$ & 10273.7 & 10269.9 & $c\bar c$ & $2^3P_1$ & - & 3942.2 & 3935.3 \\
$\chi_{b2}(2P)$ & $2^3P_2$ & $10268.65\pm0.22\pm0.50$ & 10290.6 & 10287.2 & $c\bar c$ & $2^3P_2$ & - & 3990.2 & 3983.7 \\
\midrule
\multicolumn{10}{c}{Additional bottomonium states}\\
\cmidrule(r){1-5}\cmidrule(l){6-10}
State & $n^{2S+1}L_J$ & Exp. & I & II & State & $n^{2S+1}L_J$ & Exp. & I & II \\
\midrule
$\eta_b(4S)$ & $4^1S_0$ & - & 10673.1 & 10657.0 & $\Upsilon(4S)$ & $4^3S_1$ & $10579.4\pm1.2$ & 10690.2 & 10673.4 \\
$\eta_{b2}(2D)$ & $2^1D_2$ & - & 10479.0 & 10471.0 & $\Upsilon_1(2D)$ & $2^3D_1$ & - & 10472.5 & 10464.1 \\
$\Upsilon_2(2D)$ & $2^3D_2$ & - & 10478.5 & 10470.3 & $\Upsilon_3(2D)$ & $2^3D_3$ & - & 10482.4 & 10475.0 \\
\bottomrule
\end{tabular*}
\end{table*}

We fit $\alpha_s$, $\sigma_{\rm con}$, $\sigma_{\rm smear}$, and
$m_Q$ separately for bottomonium and charmonium in each model.
We minimize the unweighted sum of squared deviations from
the measured masses of the $1^1S_0$, $1^3S_1$, $2^3S_1$, $1^1P_1$,
and $1^3P_2$ states (Table~\ref{tab:mass}).
In fitting the charmonium spectrum, we omit the
$\eta_c(2S)$ mass used in Ref.~\cite{Hong:2022sht} so that
the states used in the two systems have the same quantum
numbers. None of the radiative widths enters the fits.
In Model~II, we fix $\bar\rho=1/3~\mathrm{fm}$ and
$R=1~\mathrm{fm}$ as in the charmonium study~\cite{Hong:2022sht}.

The fitted string tension is lower in Model~II than in
Model~I by $10.6\%$ in bottomonium and $8.3\%$ in charmonium
(Table~\ref{tab:fit}). In bottomonium the other three parameters
differ by less than $1\%$ each. In charmonium the fitted values
of $\alpha_s$ and $m_c$ are $3.8\%$ and $1.2\%$ lower in
Model~II, respectively. The differences in the predicted
masses and widths reflect both the instanton potentials and
the changes in the fitted parameters.

For an observable $O$, we denote the absolute difference
from experiment by $d_k=|O_k-O_{\rm exp}|$ for Model~$k$.
The fractional decrease in $d_k$ from Model~I to Model~II is
\begin{equation}
 \mathcal R(O)=1-\frac{d_{\rm II}}{d_{\rm I}},
 \qquad d_{\rm I}\ne 0 .
 \label{eq:reduction}
\end{equation}
For $\mathcal R>0$, the Model~II prediction is closer to the
experimental central value, whereas for $\mathcal R<0$,
the Model~I prediction is closer.

Both models reproduce the five bottomonium masses used
in the fit to within 1~MeV (Table~\ref{tab:mass}). 
Of the five charmonium masses used in the fit, the two
$1P$ masses differ most from experiment. Both models
underestimate the $h_c(1P)$ mass and overestimate the
$\chi_{c2}(1P)$ mass. Experimentally, the $h_c(1P)$
mass coincides with the spin-weighted average of the
$\chi_{cJ}(1P)$ masses within uncertainties. In Models~I
and~II, the $h_c(1P)$ mass lies 7.3 and 8.6~MeV below
this average, respectively, mainly due to the smeared
spin-spin interaction from one-gluon exchange.

We fit both $1S$ masses but only the spin-triplet
mass for $2S$. The $2S$ hyperfine splitting is therefore
a prediction in both systems. From Model~I to Model~II,
it decreases from 27.4 to 27.2~MeV in bottomonium and
from 52.6 to 51.7~MeV in charmonium. Both models
reproduce the $\eta_b(2S)$ mass within the uncertainty
of the Belle measurement~\cite{Belle:2012fkf}. In
charmonium, the measured masses give a $2S$ hyperfine
splitting of 48.3~MeV, which Models~I and~II overestimate
by 4.3 and 3.4~MeV, respectively.

In Model~II, $V_{SS}^{\rm inst}$ contributes 0.85 and
0.33~MeV to the $1S$ and $2S$ hyperfine splittings in
bottomonium, respectively. The corresponding contributions
in charmonium are 5.21 and 1.75~MeV. For $2S$, the
decrease in the one-gluon-exchange contribution after
refitting outweighs the positive instanton contribution
in both systems.

The masses of the higher radial excitations are more
sensitive to the string tension because the mean
quark-antiquark separation increases with $n$. In
bottomonium, for example, the mean separation in Model~II
increases from 0.20~fm for $1S$ to 0.67~fm for $3S$
and 0.85~fm for $4S$. Both models overestimate the
$\Upsilon(3S)$ and $\Upsilon(4S)$ masses (Table~\ref{tab:mass}).
Compared with Model~I, Model~II reduces the discrepancies
with experiment by $19.3\%$ and $15.1\%$, respectively.

To separate the effect of the central instanton potential
from that of refitting the parameters, we consider the
spin-independent spacing $E_{3S}-E_{1S}$. Adding
$V_{\rm inst}$ to $V_{\rm Cornell}$ in
Eq.~\eqref{eq:radial_sch} at fixed Model~I parameters
increases this spacing from 938.9 to 985.5~MeV in
bottomonium and from 1020.0 to 1070.1~MeV in charmonium.
The lower string tension in Model~II counteracts this
increase. After refitting all four parameters, we
obtain 932.4~MeV in bottomonium and 1011.3~MeV in
charmonium, both below the corresponding Model~I values.

\begin{table*}[t]
\centering
\caption{Splittings of the $1^3D_J$ triplets in MeV. We use the
Belle and Belle~II results for bottomonium~\cite{Belle:2026aew}.
For charmonium we take differences of the PDG masses~\cite{ParticleDataGroup:2026mpi}
and add the uncertainties in quadrature, neglecting correlations.
In both systems $\Delta_{31}=\Delta_{21}+\Delta_{32}$. For bottomonium
we give only the central value of this sum. The $LS$ and $T$ columns
give the contributions of the instanton spin-orbit and tensor
interactions in Model~II. Their sum is $\delta_{\rm inst}$.
For each splitting, $\delta_C$ denotes the change in the Cornell
matrix elements from Model~I to Model~II. Thus,
$\mathrm{II}-\mathrm{I}=\delta_{\rm inst}+\delta_C$.
We calculate the splittings and $\mathcal R$ [Eq.~\eqref{eq:reduction}]
before rounding.}
\label{tab:1D}
\small
\setlength{\tabcolsep}{3pt}
\renewcommand{\arraystretch}{1.06}
\begin{tabular*}{\textwidth}{@{\extracolsep{\fill}}llrrrrrrrrr@{}}
\toprule
 & & & \multicolumn{2}{c}{Prediction} & \multicolumn{3}{c}{Instanton spin terms} &
 \multicolumn{3}{c}{Model comparison}\\
\cmidrule(lr){4-5}\cmidrule(lr){6-8}\cmidrule(l){9-11}
System & Interval & Experiment & I & II & $LS$ & $T$ & $\delta_{\rm inst}$ & $\delta_C$ & II$-$I & $\mathcal R$ (\%)\\
\midrule
$b\bar b$ & $\Delta_{21}$ & $11.8\pm1.5\pm0.4$ & 5.76 & 6.34 & $+0.427$ & $-0.208$ & $+0.219$ & $+0.358$ & $+0.577$ & 9.5\\
 & $\Delta_{32}$ & $7.6\pm2.4\pm0.6$ & 3.37 & 4.73 & $+0.641$ & $+0.134$ & $+0.775$ & $+0.584$ & $+1.359$ & 32.1\\
 & $\Delta_{31}$ & $19.4$ & 9.13 & 11.06 & $+1.068$ & $-0.074$ & $+0.993$ & $+0.942$ & $+1.935$ & 18.8\\
\addlinespace
$c\bar c$ & $\Delta_{21}$ & $49.81\pm0.78$ & 14.28 & 14.70 & $+1.727$ & $-1.244$ & $+0.482$ & $-0.064$ & $+0.418$ & 1.2\\
 & $\Delta_{32}$ & $19.20\pm0.39$ & 4.08 & 8.08 & $+2.590$ & $+0.800$ & $+3.390$ & $+0.620$ & $+4.010$ & 26.5\\
 & $\Delta_{31}$ & $69.01\pm0.73$ & 18.36 & 22.78 & $+4.316$ & $-0.444$ & $+3.872$ & $+0.555$ & $+4.427$ & 8.7\\
\bottomrule
\end{tabular*}
\end{table*}

\subsection{Fine structure of bottomonium and charmonium}
\label{sec:compare}

For the $1P$ and $1D$ triplets, we denote the mass splittings
by $\Delta_{JJ'}(1L)=M(1^3L_J)-M(1^3L_{J'})$.

\subsubsection{\texorpdfstring{The $1P$ triplets}{The 1P triplets}}

For the $1P$ triplet, we denote the spin-orbit and tensor
matrix elements by $A=\langle V_{LS}\rangle_{1P}$ and
$B=\langle V_T\rangle_{1P}$. The~splittings~are
\begin{subequations}\label{eq:P_splittings}
\begin{align}
 M(\chi_{Q1})-M(\chi_{Q0})&=A+\tfrac32 B, \label{eq:P10}\\[0.5ex]
 M(\chi_{Q2})-M(\chi_{Q1})&=2A-\tfrac35 B, \label{eq:P21}
\end{align}
\end{subequations}
where all masses refer to the $1P$ triplet. For $J=0,1,2$,
$\langle\mathbf L\cdot\mathbf S\rangle=-2,-1,1$
and $\langle T\rangle=-1,1/2,-1/10$, respectively.

For bottomonium, we use the directly measured splittings,
which differ slightly from those obtained by subtracting
the masses in Table~\ref{tab:mass}. BaBar measured the splitting in
Eq.~\eqref{eq:P10} to be $32.49\pm0.93$~MeV~\cite{BaBar:2014och}.
For Eq.~\eqref{eq:P21}, the PDG average, including the LHCb
measurement, is $19.17\pm0.20$~MeV~\cite{ParticleDataGroup:2026mpi,LHCb:2024rjv}.
For charmonium, the PDG masses give
$\Delta_{10}=95.17$~MeV and $\Delta_{21}=45.50$~MeV~\cite{ParticleDataGroup:2026mpi}.

The measured $1P$ splittings give $B=12.73$~MeV for
bottomonium and $40.23$~MeV for charmonium. Model~II gives
10.11 and 28.85~MeV, respectively, and thus underestimates
$B$ by $21\%$ in bottomonium and $28\%$ in charmonium.
The instanton contributions to $B$ are $-0.21$ and $-1.83$~MeV,
respectively.

In bottomonium, the spin-orbit matrix element $A$ increases from
12.6~MeV in Model~I to 13.2~MeV in Model~II, close to the
13.4~MeV inferred from experiment. Since $B$ enters
Eq.~\eqref{eq:P10} with a factor of $3/2$, the small value of
$B$ accounts for most of the discrepancy in $\Delta_{10}(1P)$.
The splitting increases from 28.05 to 28.33~MeV in bottomonium
but decreases from 81.88 to 79.03~MeV in charmonium.

For $\Delta_{21}(1P)$, Model~I is closer to experiment in both
systems. The splitting increases from 18.91 to 20.28~MeV
in bottomonium and from 50.16 to 54.18~MeV in charmonium.
The instanton spin-orbit and tensor contributions to
this increase are 0.64 and 0.13~MeV in bottomonium and
3.36 and 1.10~MeV in charmonium, respectively. The changes
in the Cornell matrix elements add 0.60~MeV in bottomonium
and subtract 0.44~MeV in charmonium.

\subsubsection{\texorpdfstring{The $1D$ triplets}{The 1D triplets}}

The $1D$ masses do not enter the fits. Belle and Belle~II
reported the first evidence for the $J=1$ and $J=3$ states
of the $1D$ bottomonium triplet~\cite{Belle:2026aew}.
The two measured splittings in Table~\ref{tab:1D} imply
$\Delta_{31}(1D)=19.4$~MeV in bottomonium. Models~I and~II
predict 9.13 and 11.06~MeV, respectively.

For charmonium, we use the PDG masses of $\psi(3770)$,
$\psi_2(3823)$, and $\psi_3(3842)$~\cite{ParticleDataGroup:2026mpi}.
Possible $S$-$D$ mixing in the $\psi(3770)$~\cite{Rosner:2001wave}
affects the comparison with experiment for $\Delta_{21}$ and
$\Delta_{31}$. The $\psi(3770)$ mass does not enter $\Delta_{32}$.
The measured charmonium masses give $\Delta_{31}=69.01$~MeV,
compared with 18.36~MeV in Model~I and 22.78~MeV in Model~II.
In both systems, most of the increase in $\Delta_{31}$
from Model~I to Model~II comes from the increase in $\Delta_{32}$.

The spin-spin interaction shifts all three masses by the
same amount. We calculate the matrix elements
$A_D^{\rm inst}=\langle V_{LS}^{\rm inst}\rangle_{1D}$ and
$B_D^{\rm inst}=\langle V_T^{\rm inst}\rangle_{1D}$ with the
parameters and radial wave function of Model~II. For $J=1,2,3$,
$\langle\mathbf L\cdot\mathbf S\rangle=-3,-1,2$ and
$\langle T\rangle=-1/2,1/2,-1/7$, respectively. The instanton
contributions to the two splittings are then
\begin{subequations}\label{eq:directD}
\begin{align}
 \delta_{\rm inst}\Delta_{21}&=2A_D^{\rm inst}+B_D^{\rm inst},\\
 \delta_{\rm inst}\Delta_{32}&=3A_D^{\rm inst}-\tfrac9{14}B_D^{\rm inst}.\label{eq:directD32}
\end{align}
\end{subequations}
Since $A_D^{\rm inst}>0$ and $B_D^{\rm inst}<0$ in both systems,
the instanton spin-orbit and tensor interactions partly cancel in
$\Delta_{21}$ and reinforce each other in $\Delta_{32}$.
In bottomonium, these terms contribute 0.775~MeV ($57.0\%$)
to the 1.359~MeV increase in $\Delta_{32}$ from Model~I to
Model~II. In charmonium, they contribute 3.390~MeV ($84.5\%$)
to the 4.010~MeV increase. The changes in the Cornell matrix
elements contribute 0.584 and 0.620~MeV, respectively
(Table~\ref{tab:1D}).

\begin{table*}[t]
 \centering
 \caption{Radiative transitions from $\Upsilon(2S)$, $\Upsilon(3S)$, and $\psi(2S)$.
 The photon energies in the \emph{From $M_{\rm exp}$} column are calculated
 from the experimental masses in Table~\ref{tab:mass} using Eq.~\eqref{eq:Egamma}.
 In the \emph{From $\mathcal B$} column, we multiply the measured
 branching fraction by the total width of the parent state~\cite{ParticleDataGroup:2026mpi}.
 For $\psi(2S)\to\chi_{cJ}\gamma$ we include the PDG correlations
 between these quantities. Otherwise we add the two contributions to
 the uncertainty in quadrature. For $\Upsilon(3S)\to
 \eta_b(2S)\gamma$ we multiply the CLEO 90\% confidence-level limit on the
 branching fraction~\cite{CLEO:2004jkt} by the central PDG total width.
 The last two columns give the widths calculated with
 the measured masses and the wave functions of each model.}
 \label{tab:transitions}
 \small
 \setlength{\tabcolsep}{3pt}
 \renewcommand{\arraystretch}{1.06}
 \begin{tabular*}{\textwidth}{@{\extracolsep{\fill}}lrrrrrrrr@{}}
 \toprule
 &\multicolumn{3}{c}{$E_\gamma$ (MeV)}&\multicolumn{5}{c}{$\Gamma$ (keV)}\\
 \cmidrule(lr){2-4}\cmidrule(l){5-9}
 Transition & From $M_{\rm exp}$ & I & II
 & From $\mathcal B$~\cite{ParticleDataGroup:2026mpi} & I & II & I ($M_{\rm exp}$) & II ($M_{\rm exp}$) \\
 \midrule
\multicolumn{9}{l}{\itshape Electric dipole, $2S\rightarrow1P$ ($b\bar b$)\ \normalfont\cite{CLEO:2004jkt}}\\[1pt]
$\Upsilon(2S)\to\chi_{b0}(1P)$ & 162.6 & 156.9 & 158.1 & $1.22\pm0.16$ & 1.29 & 1.32 & 1.44 & 1.44 \\
$\Upsilon(2S)\to\chi_{b1}(1P)$ & 129.8 & 129.3 & 130.1 & $2.21\pm0.22$ & 2.17 & 2.22 & 2.20 & 2.20 \\
$\Upsilon(2S)\to\chi_{b2}(1P)$ & 110.6 & 110.6 & 110.1 & $2.29\pm0.22$ & 2.27 & 2.24 & 2.27 & 2.27 \\
\addlinespace[3pt]
\multicolumn{9}{l}{\itshape Electric dipole, $3S\rightarrow2P$\ \normalfont\cite{CLEO:2004jkt}}\\[1pt]
$\Upsilon(3S)\to\chi_{b0}(2P)$ & 121.9 & 138.6 & 135.5 & $1.20\pm0.16$ & 2.18 & 2.08 & 1.48 & 1.52 \\
$\Upsilon(3S)\to\chi_{b1}(2P)$ & 99.2 & 114.6 & 111.9 & $2.56\pm0.34$ & 3.70 & 3.53 & 2.40 & 2.46 \\
$\Upsilon(3S)\to\chi_{b2}(2P)$ & 86.1 & 97.8 & 94.7 & $2.66\pm0.41$ & 3.85 & 3.57 & 2.62 & 2.68 \\
\addlinespace[3pt]
\multicolumn{9}{l}{\itshape Electric dipole, $3S\rightarrow1P$\ \normalfont\cite{CLEO:2004jkt,CLEO:2010xuh,BaBar:2011xka}}\\[1pt]
$\Upsilon(3S)\to\chi_{b0}(1P)$ & 483.8 & 510.5 & 505.4 & $0.0549\pm0.0095$ & 0.0627 & 0.0525 & 0.0535 & 0.0461 \\
$\Upsilon(3S)\to\chi_{b1}(1P)$ & 452.0 & 483.8 & 478.4 & $0.018\pm0.010$ & 0.161 & 0.134 & 0.131 & 0.113 \\
$\Upsilon(3S)\to\chi_{b2}(1P)$ & 433.4 & 465.8 & 459.1 & $0.203\pm0.027$ & 0.239 & 0.198 & 0.193 & 0.167 \\
\addlinespace[3pt]
\multicolumn{9}{l}{\itshape Magnetic dipole ($b\bar b$)}\\[1pt]
$\Upsilon(2S)\to\eta_b(1S)$ & 605.2 & 605.2 & 605.3 & $0.0176^{+0.0038}_{-0.0032}$~\cite{BaBar:2009xir,Belle:2018aht} & 0.0534 & 0.0522 & 0.0534 & 0.0522 \\
$\Upsilon(3S)\to\eta_b(2S)$ & 350.0 & 385.5 & 379.0 & $<0.0126$~\cite{CLEO:2004jkt} & 0.0106 & 0.0100 & 0.0079 & 0.0079 \\
$\Upsilon(3S)\to\eta_b(1S)$ & 912.2 & 943.0 & 937.1 & $0.0104\pm0.0017$~\cite{BaBar:2009xir,CLEO:2009nxu} & 0.0591 & 0.0560 & 0.0537 & 0.0518 \\
\addlinespace[3pt]
\multicolumn{9}{l}{\itshape Electric dipole, $2S\to1P$ ($c\bar c$)}\\[1pt]
$\psi(2S)\to\chi_{c0}(1P)$ & 260.7 & 250.5 & 250.8 & $29.5\pm1.2$ & 55.0 & 55.7 & 61.8 & 62.4 \\
$\psi(2S)\to\chi_{c1}(1P)$ & 171.3 & 173.4 & 176.5 & $28.9\pm1.2$ & 56.0 & 59.5 & 54.0 & 54.5 \\
$\psi(2S)\to\chi_{c2}(1P)$ & 127.6 & 125.3 & 124.5 & $28.2\pm1.1$ & 35.7 & 35.4 & 37.7 & 38.1 \\
\addlinespace[3pt]
\multicolumn{9}{l}{\itshape Magnetic dipole ($c\bar c$)}\\[1pt]
$\psi(2S)\to\eta_c(1S)$ & 635.3 & 635.9 & 636.1 & $1.05\pm0.15$ & 6.683 & 6.630 & 6.666 & 6.608 \\
 \bottomrule
\end{tabular*}
\end{table*}

Using Eqs.~\eqref{eq:VLS_inst} and~\eqref{eq:VT_inst},
we can write Eq.~\eqref{eq:directD32} as
\begin{equation}
 \delta_{\rm inst}\Delta_{32}
 =\frac{3}{14m_Q^2}
 \left\langle 8\,\frac{V_{\rm inst}'}{r}-V_{\rm inst}''
 \right\rangle_{1D}.
 \label{eq:instD32}
\end{equation}
In Model~II, $\langle r\rangle_{1D}$ is 0.51~fm in bottomonium
and 0.86~fm in charmonium. For the same $V_{\rm inst}$,
the expectation value in Eq.~\eqref{eq:instD32} is 2.45 times
as large in bottomonium as in charmonium. This partly compensates
for the factor $(m_c/m_b)^2=0.093$. The direct contribution to
$\Delta_{32}$ in bottomonium is thus $23\%$ of that in charmonium.

Both models underestimate $\Delta_{32}$. Model~II reduces
the discrepancy with experiment from 4.23 to 2.87~MeV
in bottomonium and from 15.12 to 11.12~MeV in charmonium.
The smaller increase in $\Delta_{32}$ in bottomonium
accounts for a larger fraction of the Model~I discrepancy
($32.1\%$ versus $26.5\%$). In bottomonium, the difference
between the two predictions is smaller than the experimental
uncertainty. In charmonium, Model~II gives 8.08~MeV,
compared with $19.20\pm0.39$~MeV from the measured masses.
For $\Delta_{21}$, the corresponding reductions in the
discrepancy are $9.5\%$ in bottomonium and $1.2\%$ in
charmonium.

The two terms in the Cornell spin-orbit potential,
Eq.~\eqref{eq:VLS}, partially cancel. For the $1D$ bottomonium
states, one-gluon exchange contributes 3.69~MeV to
$\langle V_{LS}^{C}\rangle_{1D}$ in Model~I and 3.66~MeV in
Model~II. The linear term contributes $-2.04$ and $-1.82$~MeV,
respectively, and accounts for most of the change in this
matrix element. For $\Delta_{31}$, the instanton spin-orbit
and tensor interactions together contribute 0.993~MeV
in bottomonium and 3.872~MeV in charmonium. The changes
in the Cornell matrix elements contribute 0.942 and 0.555~MeV,
respectively.
\begin{table*}[t]
 \centering
 \caption{E1 transitions from $P$- and $D$-wave states of bottomonium and charmonium.
 The photon energies in the \emph{From $M_{\rm exp}$} column are calculated
 from the experimental masses in Table~\ref{tab:mass} using Eq.~\eqref{eq:Egamma}.
 The experimental branching fractions $\mathcal B$ are from PDG 2026~\cite{ParticleDataGroup:2026mpi}.
 A dash denotes an unavailable mass or absolute branching
 fraction. The upper limit on $\psi(3770)\to\chi_{c2}\gamma$ is
 given at the 90\% confidence level. The last two columns give
 the calculated partial widths. Earlier predictions for the bottomonium
 $D$-wave decays are given in Ref.~\cite{Kwong:1988ae}.}
 \label{tab:radpred}
 \small
 \setlength{\tabcolsep}{3pt}
 \begin{tabular*}{\textwidth}{@{\extracolsep{\fill}}lrrrrrr@{}}
 \toprule
 &\multicolumn{3}{c}{$E_\gamma$ (MeV)}&\multicolumn{1}{c}{$\mathcal B$ (\%)}&\multicolumn{2}{c}{$\Gamma$ (keV)}\\
 \cmidrule(lr){2-4}\cmidrule(lr){5-5}\cmidrule(l){6-7}
 Transition & From $M_{\rm exp}$ & I & II & Experiment~\cite{ParticleDataGroup:2026mpi} & I & II \\
 \midrule
\multicolumn{7}{l}{\itshape Bottomonium, $1P\rightarrow1S$}\\[1pt]
$\chi_{b0}(1P)\to\Upsilon(1S)$ & 391.0 & 396.5 & 395.4 & $1.94\pm0.27$ & 25.7 & 25.5 \\
$\chi_{b1}(1P)\to\Upsilon(1S)$ & 422.9 & 423.4 & 422.5 & $35.2\pm2.0$ & 31.3 & 31.1 \\
$\chi_{b2}(1P)\to\Upsilon(1S)$ & 441.5 & 441.5 & 441.9 & $18.0\pm1.0$ & 35.4 & 35.5 \\
$h_b(1P)\to\eta_b(1S)$ & 487.9 & 487.9 & 487.4 & $52^{+6}_{-5}$ & 47.5 & 47.4 \\
\addlinespace[3pt]
\multicolumn{7}{l}{\itshape Bottomonium, $1D\rightarrow1P$}\\[1pt]
$\Upsilon_1(1D)\to\chi_{b0}(1P)$ & 291.5 & 282.5 & 282.1 & - & 20.9 & 20.8 \\
$\Upsilon_1(1D)\to\chi_{b1}(1P)$ & 259.0 & 255.2 & 254.5 & - & 11.6 & 11.5 \\
$\Upsilon_1(1D)\to\chi_{b2}(1P)$ & 240.1 & 236.8 & 234.7 & - & 0.619 & 0.602 \\
$\Upsilon_2(1D)\to\chi_{b1}(1P)$ & 270.5 & 260.8 & 260.7 & - & 22.3 & 22.2 \\
$\Upsilon_2(1D)\to\chi_{b2}(1P)$ & 251.6 & 242.4 & 240.9 & - & 5.97 & 5.86 \\
$\Upsilon_3(1D)\to\chi_{b2}(1P)$ & 259.0 & 245.7 & 245.5 & - & 24.9 & 24.8 \\
$\eta_{b2}(1D)\to h_b(1P)$ & - & 255.4 & 255.2 & - & 27.9 & 27.8 \\
\addlinespace[3pt]
\multicolumn{7}{l}{\itshape Bottomonium, $2P\rightarrow2S$}\\[1pt]
$\chi_{b0}(2P)\to\Upsilon(2S)$ & 207.0 & 223.5 & 220.2 & $1.38\pm0.30$ & 13.1 & 12.7 \\
$\chi_{b1}(2P)\to\Upsilon(2S)$ & 229.4 & 247.3 & 243.5 & $18.1\pm1.9$ & 17.7 & 17.1 \\
$\chi_{b2}(2P)\to\Upsilon(2S)$ & 242.3 & 263.8 & 260.4 & $8.9\pm1.2$ & 21.5 & 20.9 \\
$h_b(2P)\to\eta_b(2S)$ & 257.5 & 278.9 & 275.1 & $48\pm13$ & 25.4 & 24.6 \\
\addlinespace[3pt]
\multicolumn{7}{l}{\itshape Bottomonium, $2P\rightarrow1S$}\\[1pt]
$\chi_{b0}(2P)\to\Upsilon(1S)$ & 743.0 & 758.6 & 755.5 & $0.38\pm0.17$ & 9.36 & 9.15 \\
$\chi_{b1}(2P)\to\Upsilon(1S)$ & 764.2 & 781.2 & 777.6 & $9.9\pm1.0$ & 10.2 & 9.95 \\
$\chi_{b2}(2P)\to\Upsilon(1S)$ & 776.4 & 796.7 & 793.6 & $6.6\pm0.8$ & 10.8 & 10.6 \\
$h_b(2P)\to\eta_b(1S)$ & 825.0 & 842.4 & 839.0 & $22\pm5$ & 12.7 & 12.4 \\
\addlinespace[3pt]
\multicolumn{7}{l}{\itshape Charmonium, $1P\to1S$}\\[1pt]
$\chi_{c0}(1P)\to J/\psi$ & 303.7 & 313.5 & 313.1 & $1.35\pm0.09$ & 162.9 & 165.0 \\
$\chi_{c1}(1P)\to J/\psi$ & 389.4 & 387.1 & 384.2 & $33.9\pm1.2$ & 300.3 & 298.7 \\
$\chi_{c2}(1P)\to J/\psi$ & 429.6 & 431.5 & 432.1 & $19.0\pm0.8$ & 410.7 & 419.4 \\
$h_c(1P)\to\eta_c(1S)$ & 499.9 & 495.8 & 494.3 & $64\pm5$ & 609.0 & 614.1 \\
\addlinespace[3pt]
\multicolumn{7}{l}{\itshape Charmonium, $1D\to1P$}\\[1pt]
$\psi(3770)\to\chi_{c0}(1P)$ & 341.2 & 352.0 & 349.2 & $0.71\pm0.06$ & 446.5 & 440.9 \\
$\psi(3770)\to\chi_{c1}(1P)$ & 253.9 & 277.2 & 277.0 & $0.249\pm0.023$ & 167.1 & 168.5 \\
$\psi(3770)\to\chi_{c2}(1P)$ & 211.3 & 230.6 & 226.5 & $<0.064$ & 6.49 & 6.23 \\
$\psi_2(3823)\to\chi_{c1}(1P)$ & 300.0 & 290.4 & 290.6 & - & 344.8 & 349.0 \\
$\psi_2(3823)\to\chi_{c2}(1P)$ & 258.0 & 243.9 & 240.3 & - & 69.0 & 66.7 \\
$\psi_3(3842)\to\chi_{c2}(1P)$ & 275.9 & 247.8 & 247.9 & - & 288.8 & 292.4 \\
$\eta_{c2}(1D)\to h_c(1P)$ & - & 278.5 & 278.8 & - & 406.7 & 412.1 \\
 \bottomrule
 \end{tabular*}
\end{table*}

\subsection{Radiative transition widths}
\label{sec:radiative}

We present the radiative decay widths of bottomonium and
charmonium in Tables~\ref{tab:transitions}-\ref{tab:flavor}.
We use the masses and wave functions obtained in each model,
treating the $3S$ and $2P$ charmonium levels as unmixed
$c\bar c$ states (Table~\ref{tab:mass}).

To examine the dependence of the decay widths on the photon
energy, we also calculate the photon energy and recoil factor
using the measured meson masses, keeping the wave functions
and quark mass of each model fixed. The corresponding results
are given in the last two columns of Table~\ref{tab:transitions}.

\subsubsection{\texorpdfstring{Electric dipole transitions from $S$ states}{Electric dipole transitions from S states}}

With the predicted masses, both models reproduce the three
$\Upsilon(2S)\to\chi_{bJ}(1P)\gamma$ widths within the
experimental uncertainties. With the measured masses,
both models give 1.44~keV for $J=0$, about $1.4$ standard
deviations above the experimental central value.

Both models overestimate the corresponding
$\psi(2S)\to\chi_{cJ}(1P)\gamma$ widths. For $J=1$, the
width is $6.3\%$ larger in Model~II than in Model~I
when we use the predicted masses. With the measured
masses, the increase is only $1.0\%$, the same as
the change in $|I_{fi}|^2$. Most of the difference
between the two predictions thus comes from the
photon energy and recoil factor.

Both models overestimate the three
$\Upsilon(3S)\to\chi_{bJ}(2P)\gamma$ widths. The
predicted photon energies exceed those obtained from
the measured masses by 9--17~MeV. The factor $E_\gamma^3$
in Eq.~\eqref{eq:E1} amplifies the effect of this difference
on the widths. When we use the measured masses, both models
reproduce the widths for $J=1$ and $2$ within the quoted
uncertainties. For $J=0$, the Model~II width still exceeds
the experimental central value by about $2.0$ standard
deviations.

\begin{table*}[t]
\centering
\caption{Radiative widths of bottomonium and charmonium in keV.
We use the masses and wave functions of each model. The relative
difference $\delta_\Gamma=\Gamma_{\rm II}/\Gamma_{\rm I}-1$ is given
in percent. We obtain the experimental widths by multiplying
the measured branching fractions by the total widths of the parent
states~\cite{ParticleDataGroup:2026mpi}. For charmonium, we include
the correlations between these quantities where available.
A dash indicates that we
quote no experimental width. For $\psi(3770)\to\chi_{c2}\gamma$ and $\Upsilon(3S)\to\eta_b(2S)\gamma$, we
multiply the 90\% confidence-level upper limit on $\mathcal B$ by
the central value of the total width.}
\label{tab:flavor}
\small
\setlength{\tabcolsep}{3pt}
\renewcommand{\arraystretch}{1.055}
\begin{tabular*}{\textwidth}{@{\extracolsep{\fill}}lrrrrrrrr@{}}
\toprule
 & \multicolumn{4}{c}{Bottomonium ($b\bar b$)} &
 \multicolumn{4}{c}{Charmonium ($c\bar c$)}\\
\cmidrule(lr){2-5}\cmidrule(l){6-9}
Transition & Exp. & I & II & $\delta_\Gamma$ (\%) & Exp. & I & II & $\delta_\Gamma$ (\%) \\
\midrule
\multicolumn{9}{@{}l}{\itshape Electric dipole, $2S\to 1P$}\\[1pt]
$2^3S_1\to 1^3P_0$ & $1.22\pm0.16$ & 1.29 & 1.32 & $+2.1$ & $29.5\pm1.2$ & 55.0 & 55.7 & $+1.3$ \\
$2^3S_1\to 1^3P_1$ & $2.21\pm0.22$ & 2.17 & 2.22 & $+2.0$ & $28.9\pm1.2$ & 56.0 & 59.5 & $+6.3$ \\
$2^3S_1\to 1^3P_2$ & $2.29\pm0.22$ & 2.27 & 2.24 & $-1.3$ & $28.2\pm1.1$ & 35.7 & 35.4 & $-0.9$ \\
\addlinespace[3pt]
\multicolumn{9}{l}{\itshape Electric dipole, $3S\to 2P$}\\[1pt]
$3^3S_1\to 2^3P_0$ & $1.20\pm0.16$ & 2.18 & 2.08 & $-4.5$ & - & 96.3 & 91.6 & $-4.9$ \\
$3^3S_1\to 2^3P_1$ & $2.56\pm0.34$ & 3.70 & 3.53 & $-4.7$ & - & 94.1 & 93.6 & $-0.5$ \\
$3^3S_1\to 2^3P_2$ & $2.66\pm0.41$ & 3.85 & 3.57 & $-7.1$ & - & 53.8 & 52.3 & $-2.9$ \\
\addlinespace[3pt]
\multicolumn{9}{@{}l}{\itshape Electric dipole, $3S\to 1P$}\\[1pt]
$3^3S_1\to 1^3P_0$ & $0.0549\pm0.0095$ & 0.0627 & 0.0525 & $-16.4$ & - & 0.433 & 0.242 & $-44.1$ \\
$3^3S_1\to 1^3P_1$ & $0.018\pm0.010$ & 0.161 & 0.134 & $-16.6$ & - & 0.927 & 0.522 & $-43.7$ \\
$3^3S_1\to 1^3P_2$ & $0.203\pm0.027$ & 0.239 & 0.198 & $-17.5$ & - & 1.222 & 0.673 & $-44.9$ \\
\addlinespace[3pt]
\multicolumn{9}{@{}l}{\itshape Electric dipole, $1P\to 1S$}\\[1pt]
$1^3P_0\to 1^3S_1$ & - & 25.7 & 25.5 & $-0.8$ & $167\pm12$ & 162.9 & 165.0 & $+1.3$ \\
$1^3P_1\to 1^3S_1$ & - & 31.3 & 31.1 & $-0.5$ & $278\pm12$ & 300.3 & 298.7 & $-0.5$ \\
$1^3P_2\to 1^3S_1$ & - & 35.4 & 35.5 & $+0.4$ & $369\pm17$ & 410.7 & 419.4 & $+2.1$ \\
$1^1P_1\to 1^1S_0$ & - & 47.5 & 47.4 & $-0.2$ & $499\pm183$ & 609.0 & 614.1 & $+0.8$ \\
\addlinespace[3pt]
\multicolumn{9}{l}{\itshape Electric dipole, $2P\to 2S$}\\[1pt]
$2^3P_0\to 2^3S_1$ & - & 13.1 & 12.7 & $-3.3$ & - & 79.7 & 79.4 & $-0.4$ \\
$2^3P_1\to 2^3S_1$ & - & 17.7 & 17.1 & $-3.5$ & - & 214.6 & 205.7 & $-4.1$ \\
$2^3P_2\to 2^3S_1$ & - & 21.5 & 20.9 & $-2.7$ & - & 349.8 & 340.8 & $-2.6$ \\
$2^1P_1\to 2^1S_0$ & - & 25.4 & 24.6 & $-3.0$ & - & 398.2 & 385.4 & $-3.2$ \\
\addlinespace[3pt]
\multicolumn{9}{l}{\itshape Electric dipole, $2P\to 1S$}\\[1pt]
$2^3P_0\to 1^3S_1$ & - & 9.36 & 9.15 & $-2.3$ & - & 59.3 & 58.7 & $-1.0$ \\
$2^3P_1\to 1^3S_1$ & - & 10.2 & 9.95 & $-2.4$ & - & 75.2 & 73.5 & $-2.3$ \\
$2^3P_2\to 1^3S_1$ & - & 10.8 & 10.6 & $-2.2$ & - & 86.6 & 84.8 & $-2.1$ \\
$2^1P_1\to 1^1S_0$ & - & 12.7 & 12.4 & $-2.2$ & - & 104.5 & 102.6 & $-1.9$ \\
\addlinespace[3pt]
\multicolumn{9}{@{}l}{\itshape Electric dipole, $1D\to 1P$}\\[1pt]
$1^3D_1\to 1^3P_0$ & - & 20.9 & 20.8 & $-0.6$ & $193\pm18$ & 446.5 & 440.9 & $-1.3$ \\
$1^3D_1\to 1^3P_1$ & - & 11.6 & 11.5 & $-1.0$ & $67.7\pm6.7$ & 167.1 & 168.5 & $+0.8$ \\
$1^3D_1\to 1^3P_2$ & - & 0.619 & 0.602 & $-2.7$ & $<17.4$ & 6.49 & 6.23 & $-4.0$ \\
$1^3D_2\to 1^3P_1$ & - & 22.3 & 22.2 & $-0.3$ & - & 344.8 & 349.0 & $+1.2$ \\
$1^3D_2\to 1^3P_2$ & - & 5.97 & 5.86 & $-2.0$ & - & 69.0 & 66.7 & $-3.2$ \\
$1^3D_3\to 1^3P_2$ & - & 24.9 & 24.8 & $-0.3$ & - & 288.8 & 292.4 & $+1.3$ \\
$1^1D_2\to 1^1P_1$ & - & 27.9 & 27.8 & $-0.3$ & - & 406.7 & 412.1 & $+1.3$ \\
\addlinespace[3pt]
\multicolumn{9}{@{}l}{\itshape Magnetic dipole, $2S\to 1S$}\\[1pt]
$2^3S_1\to 1^1S_0$ & $0.0176^{+0.0038}_{-0.0032}$ & 0.0534 & 0.0522 & $-2.3$ & $1.05\pm0.15$ & 6.683 & 6.630 & $-0.8$ \\
\addlinespace[3pt]
\multicolumn{9}{l}{\itshape Magnetic dipole, $3S\to 2S$ and $3S\to 1S$}\\[1pt]
$3^3S_1\to 2^1S_0$ & $<0.0126$ & 0.0106 & 0.0100 & $-5.5$ & - & 1.461 & 1.410 & $-3.5$ \\
$3^3S_1\to 1^1S_0$ & $0.0104\pm0.0017$ & 0.0591 & 0.0560 & $-5.2$ & - & 6.343 & 6.152 & $-3.0$ \\
\bottomrule
\end{tabular*}
\end{table*}

In both systems, the largest relative differences between
the two models occur in the $3S\to1P$ E1 widths. The
positive and negative contributions to the radial integral
in Eq.~\eqref{eq:Ifi} nearly cancel. In both models,
$|I_{fi}|$ amounts to less than $5\%$ of
$\int_0^\infty dr\,|u_f(r)r u_i(r)|$ in bottomonium
and less than $3\%$ in charmonium. This near cancellation
makes $|I_{fi}|^2$ particularly sensitive to changes in
the central potential.

Adding the central instanton potential at fixed Model~I
parameters reduces $|I_{fi}|$ from 0.0643 to
$0.0548~\mathrm{GeV}^{-1}$ in bottomonium and from
0.0673 to $0.0525~\mathrm{GeV}^{-1}$ in charmonium.
After refitting, $|I_{fi}|$ increases to
$0.0597~\mathrm{GeV}^{-1}$ in bottomonium but decreases
further to $0.0512~\mathrm{GeV}^{-1}$ in charmonium.
Compared with Model~I, $|I_{fi}|^2$ is then $13.8\%$
smaller in bottomonium and $42.1\%$ smaller in charmonium.
With the predicted masses, the $3S\to1P$ widths decrease
by $16.4$--$17.5\%$ and $43.7$--$44.9\%$, respectively.
In both systems, the change in the radial integral
accounts for most of the decrease in the widths.

For $\Upsilon(3S)\to\chi_{bJ}(1P)\gamma$, both models
predict photon energies higher than those obtained
from the measured masses (Table~\ref{tab:transitions}).
When we use the measured masses, the photon energy and
recoil factor are the same in both models for each $J$.
The $13.8\%$ decrease in $|I_{fi}|^2$ from Model~I to
Model~II then leads to the same relative decrease in
all three widths.

For $J=0$, both models reproduce the experimental width
of $0.0549\pm0.0095$~keV within the quoted uncertainty.
With the predicted masses, the discrepancy with the
experimental central value decreases by $69.8\%$ from
Model~I to Model~II. With the measured masses, we
obtain 0.0535~keV in Model~I and 0.0461~keV in Model~II.

For $J=2$, the width calculated with the predicted masses
decreases from 0.239~keV in Model~I to 0.198~keV in
Model~II. This reduces the discrepancy with the measured
width of $0.203\pm0.027$~keV by $84.6\%$. Using the
measured masses gives 0.193 and 0.167~keV, respectively.

For $J=0$ and $2$, the widths obtained with the measured
masses lie below the experimental central values in both
models. Model~I gives the closer prediction in each case.
When we use the predicted masses, the higher photon
energies increase the widths through the factor
$E_\gamma^3$. The Model~I widths then exceed the
experimental central values, while the smaller Model~II
widths lie closer to them.

Both models substantially overestimate the $J=1$ width.
With the predicted masses, the width decreases
from 0.161~keV in Model~I to 0.134~keV in Model~II
($\mathcal R=18.8\%$). Even with the measured masses,
Model~II gives 0.113~keV, about six times the experimental
central value of $0.018\pm0.010$~keV~\cite{ParticleDataGroup:2026mpi}.
Badalian and Bakker~\cite{Badalian:2012mb} attributed
the small decay width to destructive interference in
the E1 amplitude arising from the spin-orbit mixing
of $\chi_{b1}(1P)$ with $\chi_{b1}(2P)$ and
$\chi_{b1}(3P)$. We use a common radial wave function
for the three $\chi_{bJ}(1P)$ states and do not include
this mixing.

With the predicted masses, all three widths decrease
by nearly the same fraction from Model~I to Model~II.
The inclusion of the instanton interactions improves
the agreement with experiment for $J=0$ and $2$ but
does not account for the small $J=1$ width.

\subsubsection{\texorpdfstring{Electric dipole transitions from $P$ and $D$ states}{Electric dipole transitions from P and D states}}

After refitting the parameters, we find that the E1 widths
for transitions from $P$- and $D$-wave states differ by
less than $5\%$ between Models~I and~II in both systems
(Table~\ref{tab:flavor}). For $1P\to1S$, the differences
are less than $1\%$ in bottomonium and at most $2.1\%$
in charmonium. The corresponding changes in $|I_{fi}|^2$
are only $0.1\%$ and $1.7\%$, respectively.

For $\chi_{c0}\to J/\psi\,\gamma$,
Models~I and~II underestimate the measured width by
4.5 and 2.4~keV, respectively, both within the experimental
uncertainty of 12~keV. For $\chi_{c1}\to J/\psi\,\gamma$,
the discrepancy decreases from 22 to 21~keV, whereas
for $\chi_{c2}\to J/\psi\,\gamma$, it increases from
42 to 51~keV. This difference arises from the photon
energies, which decrease for $J=1$ and increase for
$J=2$ in Model~II.

For the $2P\to2S$ and $2P\to1S$ transitions, the decay
widths decrease by less than $5\%$ in both systems.
For $2P\to2S$, $|I_{fi}|^2$ increases by $1.0\%$ in
bottomonium and $3.8\%$ in charmonium. The decrease
in the photon energies, however, more than compensates
for this increase owing to the $E_\gamma^3$ dependence
of the E1 decay width in Eq.~\eqref{eq:E1}. For
$2P\to1S$, both the photon energies and $|I_{fi}|^2$
decrease slightly.

The $1D\to1P$ widths differ between the two models by
at most $2.7\%$ in bottomonium and $4.0\%$ in charmonium.
For $\psi(3770)\to\chi_{cJ}(1P)\gamma$, both models
overestimate the measured widths for $J=0$ and $1$
by more than a factor of two, while the predictions
for $J=2$ lie below the experimental upper limit.
As discussed in Sec.~\ref{sec:compare}, the possible
$S$-$D$ mixing in the $\psi(3770)$ may affect these
decay widths.

In bottomonium, the total widths of the parent states
in Table~\ref{tab:radpred} are unknown. We can, however,
compare the ratios of branching fractions for two
transitions from the same initial state. For the
$1^3D_2$ decays into $\chi_{Q2}(1P)\gamma$ and
$\chi_{Q1}(1P)\gamma$, the radial integral in
Eq.~\eqref{eq:E1} cancels in the ratio, leaving only
the angular factors, photon energies, and recoil factors.

Belle and Belle~II measured this ratio for the
$\Upsilon_2(1D)$ to be
$0.66\pm0.27\pm0.15$~\cite{Belle:2026aew}.
We obtain 0.268 in Model~I and 0.264 in Model~II,
both about $1.3$ standard deviations below the
experimental central value. For the $\psi_2(3823)$,
we obtain 0.200 and 0.191, respectively, in agreement
with the BESIII measurement of
$0.28^{+0.14}_{-0.11}\pm0.02$~\cite{BESIII:psi2rad}.
With the measured masses, both models yield 0.269
for bottomonium and 0.214 for charmonium.

\subsubsection{Hindered magnetic dipole transitions}

For $2^3S_1\to1^1S_0\gamma$, we fit both the initial
and final masses. The two models therefore give nearly
the same photon energy.
In bottomonium, the squared radial overlap in
Eq.~\eqref{eq:M1} decreases by $2.2\%$ from Model~I to
Model~II, and the decay width decreases by $2.3\%$.
In charmonium, the squared overlap decreases by $3.2\%$,
but the width decreases by only $0.8\%$. The smaller
fitted charm-quark mass in Model~II increases the factor
$1/m_c^2$ in Eq.~\eqref{eq:M1} and offsets most of the
decrease in the squared overlap.

For $3S\to1S$, both the squared radial overlap and the
photon energy decrease from Model~I to Model~II. The
widths decrease by $5.2\%$ in bottomonium and $3.0\%$
in charmonium (Table~\ref{tab:flavor}). For $3S\to2S$,
the squared overlap changes by less than $0.5\%$ in
either system. The widths decrease by $5.5\%$ in
bottomonium and $3.5\%$ in charmonium, mainly because
the photon energies are lower in Model~II.

As in $2S\to1S$, the larger factor $1/m_c^2$ in
Model~II partly offsets the decrease in both $3S$
decay widths in charmonium. The fitted bottom-quark
mass changes little between the two models. All three
hindered M1 widths therefore decrease by a larger
fraction in bottomonium than in charmonium.

Both models overestimate the measured widths for
$\Upsilon(2S)\to\eta_b(1S)\gamma$ and
$\psi(2S)\to\eta_c(1S)\gamma$ by factors of about
three~\cite{BaBar:2009xir,Belle:2018aht} and
six~\cite{ParticleDataGroup:2026mpi}, respectively.
For $\Upsilon(3S)\to\eta_b(1S)\gamma$, the predicted
widths exceed the measured value by a factor of more
than five~\cite{BaBar:2009xir,CLEO:2009nxu}, whereas
those for $\Upsilon(3S)\to\eta_b(2S)\gamma$ lie below
the experimental upper limit~\cite{CLEO:2004jkt}.

For hindered M1 transitions, finite-wavelength effects
and relativistic corrections to the M1 operator enter
the transition amplitude at the same order in the
quark velocity as the spin-spin correction to the
radial overlap~\cite{Brambilla:2005zw}. In
Eq.~\eqref{eq:M1}, we include only the correction to
the radial overlap.

\section{Conclusions}
\label{sec:conclusions}

We studied how instantons affect the mass spectra and
radiative transitions of bottomonium and charmonium.
At fixed Model~I parameters, the central instanton
potential increases the spin-independent $3S-1S$ spacing
in both systems. When we refit the parameters, the
string tension decreases by $10.6\%$ in bottomonium
and $8.3\%$ in charmonium. The spacing is then smaller
than in Model~I in both systems. The predicted
$\Upsilon(3S)$ and $\Upsilon(4S)$ masses remain above
the measured values, but Model~II reduces the
discrepancies by $19\%$ and $15\%$, respectively.

The instanton spin-spin interaction contributes
positively to the $1S$ and $2S$ hyperfine splittings
in both systems. The $2S$ splitting is nevertheless
slightly smaller in Model~II because the decrease in
the one-gluon-exchange contribution outweighs the
instanton contribution.

The spin-spin interaction shifts all three $1^3D_J$
levels equally. The instanton spin-orbit and tensor
interactions partly cancel in $\Delta_{21}(1D)$ but
reinforce each other in $\Delta_{32}(1D)$. In
bottomonium, the smaller quark-antiquark separation
gives rise to a larger radial matrix element in
Eq.~\eqref{eq:instD32}. This partly compensates for
the $1/m_Q^2$ suppression of the two interactions.
Their combined contribution to $\Delta_{32}(1D)$ in
bottomonium is about one fourth of that in charmonium.

Although the $1D$ masses do not enter the fits, Model~II
brings both $1D$ splittings closer to experiment in
each system. From Model~I to Model~II, $\Delta_{32}(1D)$
increases more in charmonium than in bottomonium.
Since Model~I already gives a value closer to experiment
in bottomonium, the smaller shift accounts for a larger
fraction of the original discrepancy. Model~II reduces
this discrepancy by $32\%$ in bottomonium and $27\%$
in charmonium.

Among the radiative transitions considered here, the
$3S\to1P$ E1 widths show the largest relative decrease
from Model~I to Model~II. With the predicted masses,
all three $\Upsilon(3S)\to\chi_{bJ}(1P)\gamma$ widths
are closer to the experimental central values in
Model~II, although both models substantially
overestimate the $J=1$ width. With the measured
masses, Model~I gives better agreement for $J=0$
and $2$.

The $3S\to1P$ E1 widths decrease by a larger fraction
in charmonium than in bottomonium. For the hindered M1
widths, the relative decrease is larger in bottomonium.
The fitted bottom-quark mass changes little between
the two models, whereas the smaller charm-quark mass
in Model~II increases the factor $1/m_c^2$ and partly
offsets the decrease in the M1 widths in charmonium.

In both systems, the $3S\to1P$ E1 widths are particularly
sensitive to the central instanton potential because
the positive and negative contributions to the radial
integral nearly cancel.
Despite their $1/m_Q^2$ suppression, the instanton
spin-orbit and tensor interactions make an appreciable
contribution to the $1^3D_3-1^3D_2$ mass splitting
even in bottomonium.

\begin{acknowledgments}
\raggedright
This work was supported by the National Research Foundation of Korea (NRF) under Grant Nos. \mbox{RS-2026-25589845} (JYK) and \mbox{RS-2025-02634319} (KHH).
\end{acknowledgments}

\bibliography{references}

\end{document}